\documentclass[bibyear]{aa}  

\usepackage{graphicx}
\usepackage{txfonts}
\usepackage{array}
                                
\usepackage[backgroundcolor=yellow,linecolor=red,bordercolor=yellow,textsize=scriptsize]{todonotes}
\usepackage{natbib}
\begin{document}

   \title{First observational appearance of the  continuum spectrum of the accretion disc in a sub-Eddington super massive black hole }
\titlerunning{Observed accretion disc spectrum}
 
   \author{A. Prieto\inst{1,2}\corrauth{aprieto@iac.es}        
           \and J.A. Fernandez-Ontiveros\inst{3,4}
        \and C. Demay\inst{1,5}
        \and A. Seth\inst{6}
        \and D. Ohlson\inst{6}
        \and S. Markoff\inst{7}
        \and T. A. Davis\inst{8} 
         \and J. Beckman\inst{1}
         \and K. Goold\inst{6}
         \and X. Lopez-Lopez\inst{9}}

\institute{Instituto de Astrofisica de Canarias, 38205 La Laguna, Tenerife, Spain 
   \and Universitats-Sternwarte, Ludwig-Maximilians-Universitat Munchen, 81679 Munchen, Germany 
   \and Instituto di Astrofisica e Planetologia Spaziali (INAF APS), I00133 Roma, Italy
   \and  Centro de Estudios de Fisica del Cosmos de Aragon (CEFCA), E44001, Teruel, Spain
   \and Universite Paris-Saclay,  Departement Physique, Paris 481, France
   \and  Department of Physics and Astronomy, University of Utah, Salt Lake City, UT 84112, USA
   \and  Anton Pannekoek Institute of Astronomy, University of Amsterdam, NL1098 XH Amsterdam, the Netherlands
   \and Cardiff Hub for Astrophysics Research \& Technology,  Cardiff University, Queens Buildings, Cardiff, CF24 3AA, UK
   \and Osservatorio di Astrofisica e Scienza dello Spazio di Bologna, 40129 Bologna, Italy}
   
   \date{Received 
   }

  \abstract
{Most  supermassive black holes at the centres of galaxies in the local universe are up to six orders of magnitude less luminous that those in quasars. Although they have sufficient surrounding mass to produce stronger radiative emission, this could be   limited by an inefficient mass accretion mode. Quasars produce spectra in which the  radiative emission in the optical-ultraviolet range increases towards higher energies, the signature of a standard thin accretion disc. This feature is absent for under-luminous black holes. We present the first characterisation of a cold, variable,  thin accretion disc observed in one of the lowest accreting black holes known, in the Sombrero galaxy, $\dot{m} \lesssim10^{-5}$ in Eddington units. The detection and analysis are based on a densely sampled spectral energy distribution of the emission from the galactic nucleus,  extracted on parsec scales across  the range from radio to X-rays at several epochs. The spectrum is well reproduced by the combined emission from a  jet core, which dominates the radio to infrared range, and a cold, $10^4~K $, truncated  Sakura-Sunyaev accretion disc which dominates the near-infrared to ultraviolet range. Observations with the James Webb Telescope proved crucial for connecting the two components.  The disc has an inner radius of $\sim$ 10 gravitational radii, which is consistent with the observed  size of  Sombrero's core in the submillimetre range. The estimated accretion onto the disc could be sufficient to power the jet. This disc is a cool analogue of that unobservable in Quasars, which we show is now visible in low luminosity nuclei.  Given the large population of  sub-Eddington nuclei in the local Universe and the increasing number of detections across the redshift range,  investing in high angular resolution to detect  these cold discs in the  optical - infrared range could open a window to explore  the evolution of black hole accretion with time.}

  \maketitle
\nolinenumbers

\section{Introduction}

The observed activity in active galactic nuclei (AGN) can be explained by the processes accompanying matter accretion onto a supermassive black hole (BH) in the centre of the galaxy. An accretion disc forms around the black hole enabling the exchange of angular momentum which allows matter to fall into the hole. The simplest analytical description is due to Shakura \& Sunyaev (1973) for a solar mass binary star BH with an optically thick, but geometrically thin approximation. The spectrum of this disc is characterised by a thermal emission bump at high energies, and falls progressively towards lower energies, with the form of a power law. The peak emission of the bump is set by the effective temperature of the disc. For  the discs around supermassive black holes  in the centre of galaxies which have masses of  millions of solar masses, the peak of this emission lies in the extreme UV - X-ray  range (e.g. Frank et al. 2002). This prediction is well borne out for the actively accreting nuclei in quasars, which show a spectrum rising characteristically from UV towards the high energies (Elvis et al. 1994; Collinson et al. 2017). For nearby quasars bright enough to make the measurements, such as 3C 273, the rising of the spectrum is  also detected from the  X-rays towards lower energies, all together suggesting an emission peak somewhere in between the extreme-UV and the soft X-rays (Turler et al. 2006; Hagen et al. 2024). This spectrum rising has become known as the Big Blue Bump (BBB), the form of the spectrum is expected to be consistent with that predicted for an optically thick, geometrically thin accretion disc, the energetics of the disc is found consistent which the observed excitation of the gas  that is accreted in active BH (Ferland et al. 2020). The measurements support an effective temperature for the bump  in the range of $10^5 ~K$, in broad agreement with accretion theory. This bump is, however, absent from low luminosity AGN even though they include examples with among the highest BH masses. Their optical-UV spectra decrease towards the extreme-UV (e.g. Ho, 2008; Eracleous et al. 2010; Fernandez-Ontiveros et al 2023) and in the X-rays, the spectrum  is also observed to  decrease towards the lower frequencies at the lowest  Eddington luminosity ratios explored by Hagen et al. ( 2024), in contrast to the spectra of quasars.

Their low luminosities cannot be attributed to dust obscuration, as many of these nuclei are bright point sources, all the way to the highest observable UV frequencies (Maoz  et al. 2005; Fernandez-Ontiveros et al 2023). Nor can it be due to a lack of material to accrete:  networks of  filaments of dust and gas spiraling in towards the BH are observed in many of these objects, including in the Sombrero galaxy (Ford et al. 1994 for M87; Storchi-Bergmann et al. 2007 for NGC 1097;   Murchikova et al. 2019 for Sgr A; Prieto et al. 2014 for Sombrero; Alig et al. 2023 for Andromeda and others). These observations suggest that the efficiency of the accretion process is playing an important role. Over 90\%  of the local massive BHs are infraluminous, implying that most of the life of a supermassive  BH is in a low activity phase, with the quasar phase as a relatively short episode.    Because of their proximity and much lower BH mass, this transition, low- to active- phase, is more easily seen in the BH candidates which are members of X-ray binary stars, which can pass from an active phase in which their radiation is dominated by the accretion disc to a more quiescent phase, in which the disc is faint, and the emission is dominated by a jet.  This change of state has been interpreted as due to a change in the accretion mode (Churazov 2005, Fender \& Belloni 2004). Low luminosity AGN also often have radio jets,    but  this change of state  is harder to witness in supermassive BHs because of the long timescales involved. Still, their large numbers encourage us to aim at detecting the evolution in the energetics of the disc. The disc is predicted to be present in both the  accretion dominated phase, and in the jet-dominated phase, although in the latter phase it should be cooler. The transition may occur through  several phases as reasoned by Hryniewicz et al. (2010 and references therein) on the basis of the observational analysis of different type of  Weak-Line Quasars. The transition would cause the Big Blue Bump in quasars to  progressively shift to an optical - red   bump  reaching   effective  temperatures well below the  $10^5 -10^6 ~ K$  typical in actively accreting discs. 
Detection of the 
cold discs at temperatures  $ \sim < 10^4 ~K$ is difficult, particularly in  low luminosity galactic nuclei  because of the strong contribution of the  stellar light at these energies  as well as of the  jet emission, albeit less dominant but frequently observed in these nuclei (Nagar et al. 2005; Mezcua \& Prieto 2014).

In this article we present the observational evidence of the continuum emission of a $10^4 ~K$ accretion disc with an inner radius of 10 Rg, in a supermassive BH with one of the lowest known accretion rates,  in the nucleus of the Sombrero galaxy. This BH is accreting at a rate of between five and six orders of magnitude below its Eddington limit for its measured mass of $6.6 \times 10^8$ solar masses (Jardel et al 2011). The detection of this disc is possible because of the high angular resolution, parsec - scale, we obtained for  the Spectral Energy Distribution (SED) of the Sombrero nucleus,  spanning nine orders of magnitude in frequency from radio emission to X-rays, and having very complete spectral sampling in the UV to the  mid-IR and in the cm to the sub millimetre ranges. This spectrum shows a clear emission bump in the range between the UV and the near IR, which is readily modelled using an optically thick, geometrically thin disc, truncated at an inner radius of several Gravitational radius. This disc protrudes over the emission of the  jet core which emits in the radio to ultraviolet range. 

A cool disc in this range of temperatures has been postulated for quiescent black holes from theory and observations. A cold, truncated, disc  is a key component in the widely proposed radiatively inefficient advection-dominated models proposed for under-luminous supermassive BHs   although the disc in these models is supposed to truncate at larger Gravitational radii  than that found in this work (Abramowicz 1995; Narayan \& Yi  1995; Blandford \& Begelman 1999; Yu, Yuang \& Ho 2011; Yuan \& Narayan 2014; Nemmen et al. 2014;  Giustini \& Proga 2019).   A disk is also an integral part  in the modelling of low luminosity nuclei in which the SED emission is assumed to be dominated by a jet, the jet-disc models     (Falcke et al. 2004, Markoff et al. 2008, Maitra et al. 2011; Prieto et al. 2016; Reb et al. 2018). 

 Observationally, the evidence of a cold disc has been inferred  from the asymmetry and broad profile of  emission lines of ionised gas in the nuclear region of some sub-Eddintong supermassive BH, including  Sgr A* BH on the basis of  the broad recombination H30$\alpha$ line at 1.3 millimetre detected at a few thousand $R_g$ (Murchikova et al. 2019),  and in some nearby LLAGN  on the basis of the asymmetry of lines in the  broad line region  (e.g. Bianchi et al. 2019 and references therein). Also, a cold disc has been postulated   from the   UV continuum depression observed  in  Quasars with a weak emission line spectrum  (e.g Hryniewicz et al. 2010 and references therein).
 However,  the spectrum of a cold disc has not yet been observed, nor have its physical parameters constrained by observations of the continuum emission of the disc itself. In this work we present the detection of the  continuum spectrum of  what presumably is  a thin  disc, as derived from the  fitting analysis  of  the spectrum. The fitting   enables us to  constrain its temperature and  inner radius. 

The reasons for the disc to pass through a cool phase, for both stellar  and supermassive BH,  may include a change in the nature of the accretion flow, or in  the mode of the accretion at very low accretion rates (Falcke et al. 2004,  Churazov et al. 2005, Yuan \& Narayan 2014). In Alig et al. 2023, we argued  for  an inefficient  mass flow  to the disc via a nuclear spiral. A nuclear spiral morphology in dust and gas is often found in the central parsec of low luminosity BHs, including the most extreme sub-Eddington BH, Sgr A* and  Andromeda's BH (Genzel et al. 2010 and Alig et al. 2023 respectively). Its low efficiency in delivering mass to the centre has been shown in extensive hydrodynamic simulations  that include the effects of viscosity, shear, star formation and thermal heating (Alig et al. 2023). In contrast, actively accreting nuclei, we noticed,  show in general less organised morphology, often including straight, long filaments in dust and gas running directly into the centre (Martini et al. 2003; Muller-Sanchez et al. 2009; Prieto et al. 2014).

\section{The parsec-scale spectral energy distribution of the nucleus of the Sombrero galaxy}

The Spectra Energy Distribution (SED) of  under-luminous BHs show a remarkable  similar shape across the electromagnetic spectrum (Eracleous et al. 2010). At  parsec- scale resolutions the spectrum is well reproduced by  a broken power-law synchrotron spectrum over more than nine order of magnitude in frequency (Fernandez-Ontiveros et al, 2023),   which is expected from a self absorbed compact jet (Marscher \& Gear 1985). The spectrum of the Sombrero nucleus stands out in the sample of under-luminous BHs studied in (Fernandez-Ontiveros et al 2023) by  showing an additional component,  an emission  bump peaking in the optical-UV range  above the power law spectrum fitting   Sombrero's jet  (Fig. 1). The jet core of Sombrero is presented in Yan et al. (2024). In Fernandez-Ontiveros's et al work we suggested the bump could be due to a cold accretion disc. In order to clarify  its nature,  we have improved the SED presented in that work with additional parsec-scale data in the infrared and submillimetre ranges from JWST and ALMA observatories respectively,  and recently reported VLBI data at micro-arcsec scale from Yan et al. (2024). These new observations, together with the previous existing data are shown in Fig. 1, and  listed in Table 1 (Appendix A and B).
 
  \begin{figure*}
  \centering
  \includegraphics[width=19.5cm]{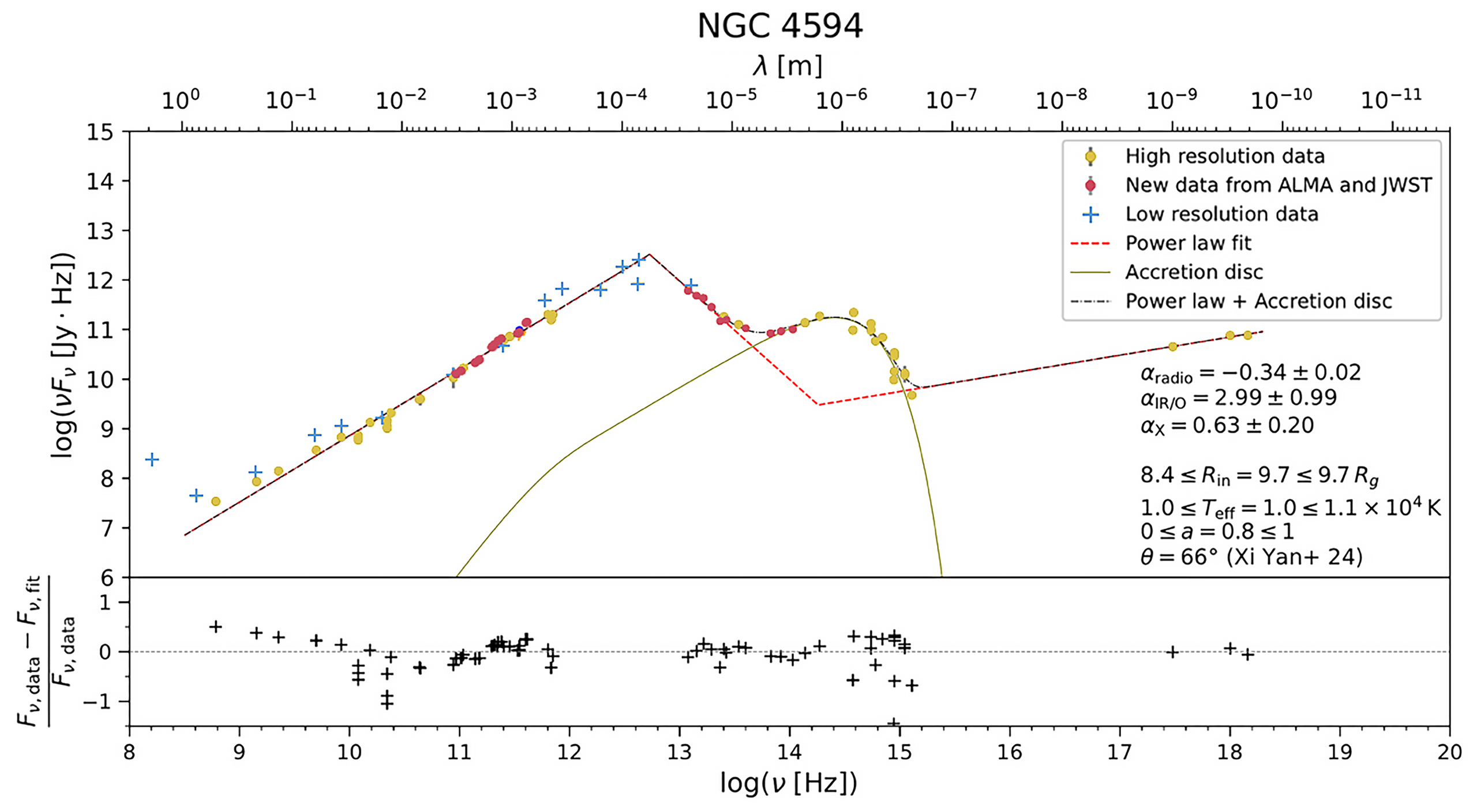}
             \label{fig1}
              \caption{  Parsec-scale Spectral Energy Distribution of the nucleus of the Sombrero Galaxy (Table 1).  The points in the plot  with error bars, are the highest available angular resolution data of the nucleus of Sombrero, they  are  corrected for dust extinction and stellar light contamination: points in yellow are from Fernandez-Ontiveros et. al. (2023), those in red are the new submillimetre-ALMA and infrared-JWST data presented in this work. The crosses in the radio - submillimetre range are low resolution data shown for comparison; they are not   used  in the SED fit.  The red dashed line is a power-law parametrisation of the emission from a  jet core (Sect. 2.2), the green solid line is the prediction from a Shakura-Sunyaev  accretion disc; the black dashed line is the total model fitted to the data (Sect. 2.2). The parameters and the uncertainty derived from the fit are indicated in the figure. $\alpha_{radio}$ is the spectral index of the jet power law, $F_{\nu} \propto  \nu^{-\alpha}$ in the radio-infrared range, $\alpha_{IRO}$ is the jet-cooling  power-law index in the infrared-optical range,  $\alpha_{X-ray}$ the power-law index of the total Component emission- jet and disc- in the optical - X-ray range. $R_{in}$ is the internal radius of the disc, $T_{\rm eff}$ is the disc effective temperature, and $a$ the BH spin. The disc angle is set to the angle of inclination of the jet on a scale of parsec from the nucleus.
}
   
   \end{figure*}
   
\subsection {Observational characterisation  of the  Sombrero's optical - infrared emission bump}  
\label{characterisation}

The nature of the emission bump is assessed on the following points: 
	1.  The peak of the emission bump occurs in the ultraviolet - optical range; it is associated with  a point-like, isolated source seen in HST -ultraviolet--optical-,  VLT-Adaptive Optics-near-infrared-and close to diffraction -limited VLT, Gemini and JWST mid-infrared- images. The detection, and location of this source is confirmed at the different observation epochs and nuclear flux levels used in the work (Kormendy et al. 1996, Maoz et al. 2005, Fernandez-Ontiveros et al. 2023 and ref. therein). The location of this source is precise down to 10 milliarcsec  (Prieto et al. 2014), its size is less than 2 pc in radius in the HST ultraviolet images which are the ones reaching the highest angular resolution in the data set sampling the bump.  Its emission  is integrated in an aperture radius of 6 pc which guaranties  the sampling of the point spread function across this wide spectral range, the stellar contribution in this aperture is removed by subtracting Sombrero's circumnuclaer emission  in a  ring of 8  to 12 pc radius;  
	2. the Sombrero's nucleus is visible up to the last observable ultraviolet frequency with HST,  the nucleus is rather dust free as evidenced in the HST data (Kormendy et al. 1996) and in parsec-scale dust maps of the nuclear region  (Prieto et al. 2014). In the latter, dust filaments of low optical thickness about 0.1 surround the nucleus  but do not cross it, and the estimated  nuclear extinction is Av $\sim< $ 0.15 mag;  
	3. There is the possibility that the  emission bump were associated with a nuclear star cluster. However,  as discussed in Kormendy et al. (1996), the expected stellar features from such population, in particular from an A type-dominated star population which is what will produce the estimated  effective temperature of T $\sim 10^4 ~K$, is not seen in the HST-FOS spectrum of the central 3 pc of Sombrero once the stellar contribution is removed. This stellar emission is however visible at radii a few parsecs further (Kormendy et al. 1996). The contribution of an even younger population is also difficult to reconcile with the observed spectrum as such a population would produce, in the  almost absence of dust extinction, a rising of the ultraviolet  continuum which is  the opposite to what it is observed; 
	4. The Sombrero's nucleus presents short term variability by factors of two and up to five in the HST near-infrared, optical and ultraviolet frequencies (Crane et al. 1993, Kormendy et al. 1996, Maoz et al. 2005, Fernandez-Ontiveros et al 2023). A comparison among the nuclear, stellar-subtracted, fluxes at the longest optical wavelength, $\sim$ 0.8 micron, where the variability is a factor of two, indicates an excess emission between the high and the low activity epochs above 55\% of the  total flux. An equivalent comparison at the highest frequencies where the nuclear variability is even higher, indicates an excess, high to low activity epochs, above 80\%. These factors are in line with those reported in Kormendy et al. (1996).  The variability arguments indicate that any residual stellar light in our stellar subtracted nuclear photometry may contribute at most 20\%. 

Putting all together, we think  the above arguments provide  compelling indication that  the  bump observed in Sombrero is dominated by a variable point-like source, presumably a  cold  accretion disc,  as  expected in sub-Eddintong supermassive BHs.

\subsection{Modelling of the spectral energy distribution:  the evidence of the cold accretion disc}

Following on the previous modelling of Sombrero SED and the new acquired IR and submillimetre data from JWST and ALMA,  Fig. 1  shows the new produced SED and fit  of the Sombrero central parsecs. The fit  combines the jet model proposed in Fernandez-Ontiveros et al. (2023) - a self absorbed synchrotron spectrum parametrised by two power laws to account for the jet particle acceleration and  cooling, and  third one for the total Compton component - and a Shakura-Sunyaev disc to fit the  Sombrero's bump (the description of the fit procedure is given in Appendix B, here we focus on the modelling results). The fit yields similar jet parameters - the jet spectral indexes and break frequency -  to those found in Fernandez-Ontiveros et al (2023)  but the  JWST infrared data allows us now to fully sample  the  bulk of the emission bump: the width of the bump from the  UV to the IR  and  its  decline  towards the  mid-IR. These features, taken together with the location of the emission peak  in the optical - UV range, and the sharp decline of the emission towards the UV allow us to reproduce the  spectrum of the bump from the UV to the IR with that of a   an accretion thin  disc,  and to constrain its parameters. The IR data further allows us to  constrain the  disc and  jet respective  contributions at their  connecting point  in the SED: this is marked   by the inflexion point  at  $\sim 6 \times 10^{14}$ Hz in the near-mid IR (Fig. 1). 

The best fit  gives a disc effective temperature $T_{\rm eff}$ close to $10^4 K$,  an internal truncation radius $R_{in}$ of 8 - 10 $R_g$, and an outer radius, lower limit, of  200 $R_g$  ($R_g = G \times M_{\rm BH} / c^{2}$, which for the Sombrero black hole mass is 6.5 Astronomical Units; G the gravitational constant and c the speed of light). The value of $T_{\rm eff}$ is  tightly constrained by the location of the  bump emission peak, and  $R_{in}$ by the  decline of the bump up to the shortest observable UV wavelength which is permitted by the hydrogen of the Galaxy. The uncertainty in these values lie in the range 10\%-15\% (Fig.1). The BH spin  is not constrained by the SED fit, after surveying the  full range of BH spin values we get similar fits to the  SED  and  parameters. The model shown in Fig. 1  corresponds to the formal BH spin value preferred by the fit. The overall residuals of  the  fit of the SED are in the range 20\% - 50\% (Fig.1), they are mostly  dominated by the scatter of the data in the UV - optical range which reflects variability of the source,  typically of a factor of two in the  UV - optical range (see Sect. ~\ref{characterisation}).
 
 \subsubsection{Previous modelling}
 Previous modelling of the SED of low luminosity AGN is mostly based on advection-dominated ADAF models, which often include the contribution of a jet and a truncated accretion disc (e.g. Yuan+ 09; Yu et al. 2011, Nemmen et al. 2014, Yuan \& Narayan 2014 and references there in). We find that ADAFs predict multiple Comptoionization components across the SED  that are not apparent in the parsec-scale spectrum of the Sombrero nucleus  shown in this work. This disconformity is also apparent for other prototype low luminosity nuclei modelled  in the above references, which  the authors classified them as jet dominated sources, including  Sombrero but also  M87, NGC 1052, NGC 1097 and others. On a formal basis, this conclusion is in line with  the single jet-disc model proposed for  these sources, e.g.  for NGC 4051 (Maitra et al. 2011),  for M87 (Prieto et al. 2016),  for  NGC 1052 (Reb et al. 2018),  for   NGC 1097 and others (Fernandez-Ontiveros et al 2023),  Sombrero (this work).

Regarding the disc, in  ADAF-based  models,   a cold,  truncated to a large radius, accretion disc is added in the SED modelling. However, the disc is   in general  hardly constrained by the data used, this can be judged from   the 
ADAF model references quoted above. Specifically for Sombrero,  for comparison purposes, we refer the reader to  Yan et al. (2024, their Fig. 5) which shows the most updated modelling  of the    Sombrero's SED with an ADAF-jet model and is based on  Fernandez-Ontiveros's et al 2023 parsec-scale data.    As  indicated by the authors, Sombrero's  emission bump in the optical - ultraviolet range is not reproduced  by their model. Still, the authors remark on the change of the spectral slope in the centimetre - submilimeter range in  the Sombrero's SED,   the submillimetre region becoming steeper. They ascribe the steepening to emission from an ADAF flow superimposed on the jet emission. Should this  be the case,  the authors claim   the jet emission had to be optically thin in this spectral region.

In the Sombrero's SED in this work, the new  JWST - ALMA data enable us to constrain the jet's synchrotron break frequency -  i.e., the jet transition from the optically thick to the optically thin  regime - to occur in the mid-IR within  the
 $10^{12}$ - $10^{13}$~Hz  range (Sect. ~\ref{energy}). The transition can be identified by the emission plateau shown by  the data itself in this range  (Fig. 1).  This location is also in line with  the determination of the break frequency from the   SED modelling, the emission peak seen in the fit in the mid-IR which marks the change of spectral slope of the synchrotron spectrum  We think that the local variations  in the slope of the spectrum  in the  centimetre - submillimetre range identified by Yan et al. (2024) rather reflect  changes in the jet opacity,  expected in compact jet cores (Marscher \& Gear 1985).

\section{Energetics}.
\label{energy}

In this section, we  evaluate  whether the accreted power by the cold disc may still account  for the main energetic output of Sombrero core, which is the jet. 
A first order estimate of the  power due to  accretion can be inferred from the integrated continuum spectrum of the disc, with a result $L_{disc} = 3 \times 10^{40} ~erg~sec^{-1}$, within a factor of two, to account for the average variability of the Sombrero core in the ultraviolet-visible range (see Sect. ~\ref{characterisation}). We compare this luminosity with the principal energetic component of the core, the jet.  We infer the jet-core radiative luminosity, $L_{rad_jet}$, at the frequency where the jet becomes optically thin, which gives us the means to estimate its maximum radiative power.  From the fit to the SED, this frequency, referred to as the  jet break frequency, is at $\sim 6 \times 10^{12}$ ~Hz (Fig. 1). From observations, data on parsec scales is not existing at around this frequency, only at the much lower kpc scale resolution (Appendix B), which are shown with yellow crosses in Fig. 1. 
In spite of this limit to the resolution, the data near the break are in good agreement with the predicted fluxes of our SED fit
in the $10^{12} - 10^{13} ~ Hz$ range (see Fig. 1). The low resolution data shows a relatively flatter distribution around  the  break frequency predicted by our fit, and we expect this form to be indeed  a more realistic transition from the  optically thick to   thin regime of the jet as, e.g., it is spectrally sampled  in M87 (Prieto et al. 2016). Thus, from this observational prescription, we estimate the jet radiative power  at  the nearest frequency to this transition region  for which we have data on parsec scale. This is from JWST data, the nearest frequency  is  $2 \times 10^{13}$~ Hz, and  gives a value $L_{rad-jet}$ =$ 5 \times 10^{40} ~erg~sec^{-1}$.  Using the fit-derived break gives, which is lower, gives a  commensurate estimate. 

The jet mechanical energy, inferred from the pressure exerted by the 10 kpc jet of Sombrero on the surrounding medium,  is $L_{kin-jet}$ = $3 \times10^{40} erg~sec^{-1} $ (Yang et al. 2024). However, $L_{kin-jet}$ at 10 kpc may not entirely represent the power at the core. We derive an alternative estimate using the correlations between the jet power and the synchrotron luminosity widely  used in the literature, we use  the last update  in Cavagnolo  et al. (2010), see also Heckman et al. (2014). These correlations have relatively large uncertainty, especially in the regime of low luminosity sources which is  the Sombrero BH case, thus we provide a range of values $L_{kin-jet}  \sim 10^{40} - ~5 \times10^{41} erg~sec^{-1}$. 

Putting all together, we find the above  energies to be  in the same range of orders of magnitude. They may still represent some percent of the  accreting mass  by the disc, on the assumption of a standard mass to energy conversion factor of  6\% (Frank et al. 2022). The  modest mass accretion  they  represent could still be balanced by the disc.

There is still an issue of the highly ionised, with ionisation potential of up to 120 eV, seen with JWST in the nucleus of Sombrero (Goold et al. 2024; Elford \& Prieto in prep,). In quasars, this gas is expected to be generated by an accretion disc whose emission dominates the ionising continuum  in  the extreme UV - X-rays (Ferland et al. 2020), this is not the case of Sombrero.  In Fernandez-Ontiveros et al. (2023), we show that the ionisation  and excitation of this gas in Sombrero can be produced by the ionising spectrum  generated by the  Compton emission of the jet,  i.e., the X-ray - optical power-law  in Fig. 1. In the present work, the power law represents the total Compton emission due to the jet and  disc.
The detailed analysis by  Acharya et al. (2026), shows that  this  approximation holds for the  sample of LLAGN observed with JWST which include our  ReveaLLAGN sample (Goold et al. 2024) and available archive data. 

\section{Core size}

Interferometric observations at the highest attainable frequency, 88 GHz, give an image of the core of the Sombrero with a size of 25 $\pm 5$ Schwarzschild radii,  equivalent to app = 12 $R_g$ (Yan et al.  2024). This size is in the limits of the predicted  inner radius of the accretion disc we derive,  between 8 to 10 $R_g$  (Fig. 1).
The two independent estimates yield comparable sizes for the innermost region of Sombrero's nucleus where  the jet and the disc are likely to be linked. Taking into account the location of the  jet break frequency  (Sect. ~\ref{energy}, Fig. 1),  the 88 GHz frequency  still lies  in the optically thick regime of the jet, and thus  12 $R_g$ could well represent an upper limit for the core size. We would expect the jet's core and the jet launching region to be located at radii of the order of the disc's $R_{in}$, which, our result suggests, is  $ \sim 10~ R_g$. 

\section{Discussion and final remarks}

The compilation of a parsec-scale Spectral Energy Distribution of the Sombrero nucleus with a dense spectral sampling particularly  in the  ultraviolet - infrared range has proved essential to characterise  the optical emission observed in the spectrum, which we can reproduce with a cold, truncated Sakura-Sunyaev accretion disc. The effective temperature of the disc is $10^4 ~K$, the inner radius $\sim$ 10 $R_g$ ( $\sim ~<$ 60 Astronomical Units).  The proximity of the Sombrero galaxy, a possible midl activity of the disc and fine angular resolution of the data  may have facilitated the detection (Sect. 2.1).

The Sombrero nucleus is among the most sub-Eddington BH known,  $\sim 10^{-5}$ in Eddington units.  The sub-Eddington nature  and the lack of evidence of the Quasar -like accretion disc, the BBB,  in  the spectrum of these sources
 has led to  the idea that the disc in these nuclei is evolving  to a relatively quiescent, cold phase, the interior  of the disc becoming inactive, effectively nulling the expected emission in the UV- X-ray if  they were accreting at normal rates. The  imprint of this cold phase would be marked by a shift of the disc effective temperature to lower energies in the optical - IR. 
 On observational basis, we note in Sect. 1 on the ubiquity of nuclear spirals in dust and/or gas associated with   sub-Eddington BHs, including emblematic LLAGN as SgA*,  Andromeda,  M87 and others (see Sect. 1). The evidence in Sombrero is less direct as the central spiral is close to edge-on (Prieto et al. 2014).  Extensive hydrodynamic simulations focused on the Andromeda nucleus demonstrate   the inefficiency of these structures in transporting matter  to the central parsec (Alig et al. 2023). Given this inefficiency, the development of these structures in galactic centres could induce a progressive lethargy of the accretion disc eventually making it  inactive.

Previous  evidence for a cold accretion disc in sub-Eddington BHs has been mostly provided from the analysis of the double peak profile of  recombination emission lines, also from the UV fall-off seen in Qso with weak emission lines. In this work we rise the evidence for the detection of the disc spectrum itself, which allows us to characterise  its main properties,  temperature, size and luminosity.  Compton scattering of disc photons by jet electrons is expected to contribute at high energies.  Observationally, we cannot isolate this component from that of the jet, still we can provide an estimate of the peak emission on the assumption  of jet Lorentz factors of a few hundred, typical in  radio-galaxies,  and the frequency of the  emission peak of the disc in the optical - IR. On these basis,  the Compton emission  is expected in the   $10^{20} Hz$ range (Appendix C).  On a speculative basis,   we note on the recent  detection of gamma-rays  in LLAGN  by Karwin et al. ( 2026) which could   tentatively be linked with the  Compton component of a cold disc in these sources.

To explain the change of accretion phenomenology from quasars to sub-Eddington nuclei, a change    to an advection -dominated mode of accretion is largely advocated in the literature. Within this ADAF context, some LLAGN, included Sombrero, are  classified  as  jet - dominated: the jet contribution included in these models dominates the broadband emission whereas the Compton orders predicted by the ADAF are not apparent in the SED (Sect. 2.2).  On this respect, the proposed jet -dominated nature by  ADAF+jet+disc models is in line  with the jet+disc model proposed in this work for Sombrero. An important difference though is that  ADAF requires a large inner disc radius for  the disc  whereas that found here for  Sombrero  is in the range of several $R_g$.
Perhaps the quantification of the jet and accretion disc presented in this work could help refining the relevance of the ADAF flow. The study of other  sub-Eddington BHs are needed to confront the results presented in this work. From our side, as part of the study of the RevealLLAGN  sample, we anticipate  on an equivalent study in progress on the SED of M87 with the addition  of  contemporaneous JWST and HST data and  excellent spectral sampling in the IR. This is  allowing us  a time dependent characterisation  of the jet emission and  the accretion disc. 

The dominant population of low active BH at low redshift indicates that  BHs  spend most of their time in a dormant state. We may expect a large population of dormant BHs at high redshift.   The difficulty in getting this demography is the low luminosity of these nuclei. JWST has shown that these BH show a wide range of  coronal lines,  a feature that can effectively be used to  uncover the demography of low activity Bus  at high redshift.  Deep  high angular resolution observations of these  BHs should unveil a wide  range of  accretion disc temperatures depending on the BH activity phase, and open the possibility to trace  the evolution of accretion activity with time.
 
\begin{acknowledgements}
 A.P. thanks E. Churazov and the Munich Astrophysical Computational group for discussions; C.D., an European ERASMUS+ at the IAC;  X.L.L. a master degree at the IAC.
 
 \end{acknowledgements}

\onecolumn
\begin{longtable}{crrlcp{3.5cm}c}
\caption{\label{table:1}Parsec-scales spectral energy distribution of the nucleus of the Sombrero galaxy}\\ 
\hline\hline    
 $\nu$ & $F_{\nu}$ &  error-$F_{\nu}$ & Aperture-$F_{\nu}$ & Date-$F_{\nu}$ & Notes & Ref. \\
 \hline
 Hz & mJy &  mJy &  arcsec & dd/mm/yyyy & & \\
 \hline
  \endhead
  \hline
  \endfoot
  \hline
 1.451e+18 & 5.3e-5 & 8.e-6 & $\sim$2 & $31/05/2001$ & Chandra 2-10 keV, N(H) = 2.2e+21$cm^{-2}$ & GM06 \\
 1.003e+18 &7.6e-5 & 2.e-6 & $<$2.3 & $02/12/2008$ & Chandra 0.3-8 keV, N(H) not provided  & GRI11\\
 3.022e+17 & 1.5e-4 & 1.e-5 & 7 & $28/12/2001$ & XMM 0.5-2 keV, N(H) = 1.9e+21$cm^{-2}$ &  PEL03\\ 
 3.022e+17 & 1.5e-4 & -  & 15 & 11/01/1992 - 17/07/1994 & ROSAT HRI 0.1 - 2.4 keV, N(H) average & FAB97 \\
 1.288e+15 & 3.7e-3 & 0.1e-3 & 0.15 & 14/03/1994 & HST/FOC F220W, sky 0.2"-0.3" &FO23\\
  1.105e+15 &  11.e-3 &  4.e-3 &                0.15 & 24/03/2003            & HST/ACS-HRC F250W, sky 0.2"-0.3"                    & FO23  \\
 1.105e+15 &  12.e-3 &  4.e-3 &                0.15 & 05/05/2003            & HST/ACS-HRC F250W, sky 0.2"-0.3"                    & FO23  \\
 1.105e+15 &  11.e-3 &  4.e-3 &                0.15 & 09/06/2003            & HST/ACS-HRC F250W, sky 0.2"-0.3"                    & FO23  \\
 8.930e+14 &  16.e-3 &  2.e-3 &                0.15 & 14/01/2009            & HST/WFPC2 F336W, sky 0.2"-0.3"                      & FO23  \\
 8.921e+14 &  33.e-3 &  5.e-3 &                0.15 & 24/03/2003            & HST/ACS-HRC F330W, sky 0.2"-0.3"                    & FO23  \\
 8.921e+14 &  38.e-3 &  6.e-3 &                0.15 & 05/05/2003            & HST/ACS-HRC F330W, sky 0.2"-0.3"                    & FO23  \\
 8.921e+14 &  36.e-3 &  6.e-3 &                0.15 & 09/06/2003            & HST/ACS-HRC F330W, sky 0.2"-0.3"                    & FO23  \\
 8.820e+14 & 11.0e-3 & 0.3e-3 &                0.15 & 29/03/1992            & HST/FOC F342W, sky 0.2"-0.3"                        & FO23  \\
 6.948e+14 & 100.e-3 &  5.e-3 &                0.15 & 08/06/2003            & HST/ACS-WFC F435W, sky 0.2"-0.3"                    & FO23  \\
 6.017e+14 &  98.e-3 &  3.e-3 &                0.15 & 29/03/1992            & HST/FOC F502M, sky 0.2"-0.3"                        & FO23  \\
 5.471e+14 &  24.e-2 &  4.e-2 &                0.15 & 14/04/1996            & HST/WFPC2 F547M, sky 0.2"-0.3"                      & FO23  \\
 5.471e+14 &  18.e-2 &  5.e-2 &                0.15 & 19/12/1994            & HST/WFPC2 F547M, sky 0.2"-0.3"                      & FO23  \\
 3.811e+14 &  58.e-2 &  7.e-2 &                0.15 & 14/04/1996            & HST/WFPC2 F791W, sky 0.2"-0.3"                      & FO23  \\
 3.752e+14 &  26.e-2 &  4.e-2 &                0.15 & 19/12/1994            & HST/WFPC2 F814W, sky 0.2"-0.3"                      & FO23  \\
 1.868E+14 &     1.0 &    0.1 &                0.15 & 10/07/1997            & HST/NIC2 F160W, r = 0.15", sky 0.2"-0.3"            & TW   \\
 1.376e+14 &    1.00 &   0.04 &                0.15 & 22/03/2010            & VLT/NaCo Ks, sky 0.2"-0.3"                      & FO23  \\
 3.430e+13 &     3.7 &    0.6 &                ~0.5 & 20/02-02/05/2008      & Gemini/T-ReCS 8.74 um, average value                & ASM14 \\
 2.525e+13 &     7.2 &    0.6 &                0.75 & 22/02/2010            & VLT/VISIR 11.88 um & FO23  \\
 1.067e+14 &   0.955 &    0.1   &                0.15 & 07/07/2023            & JWST/NIRSpec F277W, ID: 2016, SPhot & TW    \\
 8.325e+13 &   1.109 &    0.1    &                0.15 & 07/07/2023            & JWST/NIRSpec F356W, ID: 2016, SPhot   & TW    \\
 6.725e+13 &   1.244 &    0.1   &                0.15 & 07/07/2023            & JWST/NIRSpec F444W, ID: 2016, SPhot  & TW    \\
 3.985e+13 &    2.70 &   0.06 &                 0.5 & 07/06/2024            & JWST/MIRI F770W, ID: 06565, sky 0.6"-0.7"           & TW    \\
 2.654e+13 &     5.9 &    0.1 &                 0.7 & 07/06/2024            & JWST/MIRI F1130W, ID: 06565, sky 0.8"-1.0"          & TW    \\
 2.329e+13 &     6.4 &    0.1 &                 0.7 & 07/06/2024            & JWST/MIRI F1280W, ID: 06565, sky 0.8"-1.0"          & TW    \\
 1.944e+13 &  14.522 &   0.14 &                 0.7 & 04/07/2022            & JWST/MIRI F1500W, ID: 2016, SPhot    & TW    \\
 1.650e+13 &  26.217 &     0.3 &                 0.7 & 04/07/2022            & JWST/MIRI F1800W, ID: 2016, SPhot    & TW    \\
 1.420e+13 &  34.437 &     0.3 &                 0.7 & 04/07/2022            & JWST/MIRI F2100W, ID: 2016, SPhot    & TW    \\
 1.192e+13 &  51.074 &     0.5   &                 0.7 & 04/07/2022            & JWST/MIRI F2550W, ID: 2016, SPhot    & TW    \\
  412.0e+9 &  345.08 &   4.83 &                     & 16/06/2023            & ALMA 2022.1.00506.S                      & TW    \\
  410.0e+9 &  346.64 &   4.88 &                     & 16/06/2023            & ALMA 2022.1.00506.S                      & TW    \\
  410.0e+9 &  342.41 &   4.89 &                     & 16/06/2023            & ALMA 2022.1.00506.S                      & TW    \\
  398.0e+9 &  343.08 &   4.92 &                     & 16/06/2023            & ALMA 2022.1.00506.S                      & TW    \\
  350.5e+9 &  253.58 &   3.75 &                     & 09/06/2023            & ALMA 2022.1.00506.S                       & TW    \\
  348.5e+9 &  250.51 &   3.73 &                     & 09/06/2023            & ALMA 2022.1.00506.S                       & TW    \\
  338.5e+9 &  249.29 &   3.70 &                     & 09/06/2023            & ALMA 2022.1.00506.S                      & TW    \\
  336.5e+9 &  249.16 &   3.73 &                     & 09/06/2023            & ALMA 2022.1.00506.S                       & TW    \\
  242.0e+9 &  268.70 &   2.78 &                     & 24/05/2023            & ALMA 2022.1.00506.S                      & TW    \\
  240.0e+9 &  269.26 &   2.80 &                     & 24/05/2023            & ALMA 2022.1.00506.S                      & TW    \\
  226.0e+9 &  263.12 &   2.88 &                     & 24/05/2023            & ALMA 2022.1.00506.S                      & TW    \\
  224.0e+9 &  262.06 &   2.92 &                     & 24/05/2023            & ALMA 2022.1.00506.S                       & TW    \\
  210.0e+9 &  238.65 &   1.76 &                     & 30/04/2023            & ALMA 2022.1.00506.S                       & TW    \\
  208.0e+9 &  237.00 &   1.80 &                     & 30/04/2023            & ALMA 2022.1.00506.S                       & TW    \\
  198.0e+9 &  227.78 &   1.82 &                     & 30/04/2023            & ALMA 2022.1.00506.S                       & TW    \\
  196.0e+9 &  224.82 &   1.80 &                     & 30/04/2023            & ALMA 2022.1.00506.S                       & TW    \\
  152.0e+9 &  163.17 &   0.97 &                     & 29/04/2023            & ALMA 2022.1.00506.S                       & TW    \\
  150.0e+9 &  161.65 &   0.96 &                     & 29/04/2023            & ALMA 2022.1.00506.S                      & TW    \\
  140.0e+9 &  156.38 &   0.99 &                     & 29/04/2023            & ALMA 2022.1.00506.S                       & TW    \\
  138.0e+9 &  155.14 &   0.99 &                     & 29/04/2023            & ALMA 2022.1.00506.S                       & TW    \\
  104.5e+9 &  143.94 &   0.54 &                     & 27/04/2023            & ALMA 2022.1.00506.S                       & TW    \\
  102.5e+9 &  143.05 &   0.54 &                     & 27/04/2023            & ALMA 2022.1.00506.S                       & TW    \\
  92.50e+9 &  137.28 &   0.63 &                     & 27/04/2023            & ALMA 2022.1.00506.S                      & TW    \\
  92.50e+9 &  135.92 &   0.64 &                     & 27/04/2023            & ALMA 2022.1.00506.S                       & TW    \\
  706.0e+9 &    286. &    14. &         0.25 x 0.20 & 03/06/2012            & ALMA band 9                             & FO23  \\
  680.0e+9 &    232. &    13. &         0.25 x 0.21 & 03/06/2012            & ALMA band 9                              & FO23  \\
  635.0e+9 &    315. &    15. &         0.26 x 0.22 & 03/06/2012            & ALMA band 9                              & FO23  \\
  350.0e+9 &    278. &     5. &           0.5 x 0.4 & 03/06/2012            & ALMA band 7                              & FO23  \\
  286.0e+9 &    255. &     4. &           0.6 x 0.5 & 03/06/2012            & ALMA band 7                             & FO23  \\
  252.0e+9 &    244. &     4. &           0.7 x 0.6 & 02/06/2012            & ALMA band 6                              & FO23  \\
  221.0e+9 &    233. &     4. &           0.8 x 0.6 & 02/06/2012            & ALMA band 6                              & FO23  \\
  108.0e+9 &    154. &     4. &           1.9 x 1.2 & 02/06/2012            & ALMA band 3                              & FO23  \\
   93.7e+9 &    137. &     4. &           2.1 x 1.5 & 02/06/2012            & ALMA band 3                              & FO23  \\
    88.e+9 &   120.7 &   58.8 &     < 0.3 x 0.1 e-3 & 05/02/2021            & VLBI, core                                 & XI24  \\
    44.e+9 &   90.35 &   28.1 & 0.368e-3 x 0.145e-3 & 05/02/2021            & VLBI, core                                          & XI24  \\
  43.21e+9 &     91. &     9. &   0.86e-3 x 0.23e-3 & 23-30/03/2011         & VLBA, core                                          & HAD13 \\
  23.80e+9 &     88. &     9. &   0.97e-3 x 0.37e-3 & 23-30/03/2011         & VLBA, core                                          & HAD13 \\
    22.e+9 &    50.2 &   10.0 & 0.791e-3 x 0.278e-3 & 05/02/2021            & VLBI, core                                          & XI24  \\
    22.e+9 &    46.4 &    9.3 & 0.853e-3 x 0.289e-3 & 10/05/2021            & VLBI, core                                          & XI24  \\
    22.e+9 &    65.6 &   13.1 & 0.857e-3 x 0.263e-3 & 03/08/2021            & VLBI, core                                          & XI24  \\
  15.36e+9 &     87. &     9. &   1.43e-3 x 0.54e-3 & 23-30/03/2011         & VLBA, core                                          & HAD13 \\
    12.e+9 &    60.5 &   12.1 &  1.22e-3 x 0.455e-3 & 08/02/2021            & VLBI, core                                          & XI24  \\
    12.e+9 &    49.4 &    9.9 &   1.3e-3 x 0.499e-3 & 10/05/2021            & VLBI, core                                          & XI24  \\
    12.e+9 &    54.2 &   10.8 &  1.27e-3 x 0.481e-3 & 03/08/2021            & VLBI, core                                          & XI24  \\
  8.416e+9 &     80. &     8. &   2.42e-3 x 1.03e-3 & 23-30/03/2011         & VLBA, core                                          & HAD13 \\
  4.990e+9 &     74. &     7. &   4.53e-3 x 1.95e-3 & 23-30/03/2011         & VLBA, core                                          & HAD13 \\
  2.266e+9 &     62. &     6. &   9.44e-3 x 3.83e-3 & 23-30/03/2011         & VLBA, core                                          & HAD13 \\
  1.430e+9 &     60. &     6. &   23.6e-3 x 5.70e-3 & 26/04/2008            & VLBA, core/total                                    & HAD13 \\
    6.1e+8 &     56. &     5. &                 0.1 & 03/1975               & WSRT                                                & BRU76 \\
 \hline
\end{longtable} 
\tablefoot{The columns correspond to the observing frequency, the  flux and error in mJy, the  aperture radius for the flux,  the  observing date, the column Notes lists  the  observing facility, the filter or energy range used, the observation ID for the new JWST and ALMA data,  the  ring radii for sky subtraction if applicable, and the H column density, N(H), for the X-ray data as available.  The last column gives the reference for the observations. SPhot refers to synthetic photometry applied to the JWST NIRs and MIRI spectroscopic data, see Appendix A. For the ALMA 2022 data, the aperture is nuclear.}
\tablebib{ASM14: Asmus et al. 2014,
 BRU76: de Bruyn et al. 1976,
 FAB97: Fabbiano \& Juda 1997,
 FO23: Fernandez-Ontiveros et al. 2023,
 GM06: Gonzalez-Martin et al. 2006,
 GRI11: Grier et al. 2011,
 HAD13: Hada et al. 2013,
 PEL03: Pellegrini et al. 2003,
 TW: This Work;
 Y24: Yan et al. 2024}

\twocolumn
\begin{appendix}
\nolinenumbers

\section{Improved sampling of  Sombrero's spectral energy distribution: new JWST -- ALMA data, and implications}
\label{improved sampling}
In the 1 - 20 $\mu$m range,  the previous  SED of Sombrero's nucleus- shown with yellow points in Fig. 1 - was sampled with four photometric fluxes extracted at parsec-scales, at 1.6, 2.,  8.7 and 11.88 $\mu$m respectively. These data fall in the $2 \times 10^{13} - 3 \times 10^{14}$~Hz range. In this work we provide an almost continuous sampling of this range with additional nuclear fluxes extracted  at parsec-scales  with the JWST  -NIRSpec and -MIRI spectrographs, and -MIRI cameras (Table 1). This data is identified with red points in Fig. 1. We  extracted these nuclear fluxes in three different aperture radii that commensurate with the change  of the JWST angular resolutions across this wide spectral range. The aperture radii range  from r = 0. 15 arcsec,  $\sim$ 6.5 parsec,  in the 2 - 6  $\mu$m range, to r=  0.7 arcsec, $\sim$ 30 parsec, in the mid- infrared,  6  - 24 $\mu$m range. We applied synthetic photometry in the nuclear, stellar light subtracted, NIRs and MIRI spectra - Ohlson et al. (2026)-  using the transmission profiles of JWST broad band filters centred at wavelengths that overlap with the those in the spectra. Specifically, we used the NIRCam filters F277W, F356W, F444W  in the 2 - 6  $\mu$m range,  and  the MIRI filters F1500W, F1800W, F2100W in the 8 - 24 $\mu$m  range. For the JWST MIRI images, we integrated the point-source nuclear emission in the images within the aperture radius quoted above. We subtracted  the stellar contribution in these aperture using the median value of the emission in a circumnuclaer ring  (Table 1). 

 We  found a systematic shift between our synthetic photometry extracted from the MIRI spectra and our point-like photometry extracted from the MIRI camera. We noted however that the  MIRI imaging photometry was already in excellent agreement, in flux and spectral trend, with our  previous existing  photometry at 8 and 18  $\mu$m obtained with the  VLT and Gemini observatories respectively, and the NIRCam  photometry also was in agreement  with our previous HST and VLT point-like photometry at 1.6 $\mu$m and 2 $\mu$m respectively (Fernandez-Ontiveros et al 2023).Thus, to overcome the issue, we scaled the  synthetic-photometry from the MIRI spectra  to match the photometry extracted from the MIRI imaging-camera. To determine this scale factor, the MIRI F1130W image  at 11.3 $\mu$m, which is a spectral region with minor contribution from the galaxy  stellar emission and thus should  sample well the pure  nuclear emission, was taken as reference for estimating the scaling factor. This was found to be a factor two. With this scaling, the MIRI and NIRSpec synthetic photometry match all the point-like photometry extracted from the images. The MIRI and NIRSpec data listed in  Table 1 are scaled by this factor, the entries in the table are identified in the Notes Column as SPhot.

The improved  sampling of the infrared region enables us to measure two things: 1, the spectral width and  decay of the emission bump  from to the optical to the infrared,  which all together fits  the Sakura-Sunyaev predicted shape, and 2,  the  spectral region where the  disc and jet   overlap their  emission, which is found  in the mid-Infrared. As shown in Fig. 1,  the data from $\sim 10^{14}$~Hz on  follows a smooth decay towards the infrared,  in line with the  predicted 
$ \nu^{-1/3}$ decay from a disc. Further in the mid-IR,    an  inflexion region,  $\sim 6 \times 10^{13}$~Hz,  in the SED is apparent. This point marks the connexion between the accretion disc,  decaying towards lower frequencies, and the jet emission,  which opposite to the disc it rises up towards  lower frequencies eventually dominating  the disc contribution.

Regarding the new ALMA data,  the new sampling in the $10^{11}$~Hz to $10^{12}$~ Hz range  (also shown as red points in Fig. 1), enables us  to get a tighter  constrain  of the jet break frequency  predicted by a self absorbed compact jet. This data  tightly overlap with  the trend defined by the  previous cm - submilimetre  data,  all together  defining a wider spectral coverage up to  much  higher frequencies than the previous SED. The whole  data set defines a continuous, increasing with frequency,  emission trend  which is well  fit by the  broken power-law jet model (Sect. 2.2). The derived  jet break -frequency  is at  $\sim 6 \times 10^{12}$~Hz, and this break happens to be  in line with the existing low resolution data in this range.  On the basis of the break frequency,  an estimate of the energetics of Sombrero's  jet core is given in  Sect. ~\ref{energy}.

The table 1  includes the data used to compile and fit the SED in Fig. 1. The entries in the ultraviolet - optical and near-infrared range are corrected for dust extinction by Av = 0.14 mag (Schlafly \& Finkbeiner 2011;  Cardelli et al. 1989 (see Sect. ~\ref{characterisation}). Those at high energies are corrected by the N(H) value as specified in the table. The table is  available for free download at CDS and at the PARSEC project\footnote{$https://research.iac.es/proyecto/parsec/main/index.php$}. The low resolution data are  available at CDS\footnote{anonymous ftp to cdsarc.cds.unistra.fr (130.79.128.5) and at $https://cdsarc.cds.unistra.fr/viz-bin/cat/J/A+A/670/A22$}

\section{Fitting of the spectral energy distribution with an accretion disc and a jet}
\label{fit}
We model the infrared - optical - ultraviolet  bump in the SED with a geometrically thin disc.  The disc spectrum is generalised for a Kerr black hole to include the effect of the BH spin. We follow  the photon transfer function for accretion disks around a Kerr black hole (Speith, Riffert \& Ruder 1995). In the analytical description of the disc, the following parameters are fixed from observations: the BH mass, $6.6 \times 10^8~M_\odot $ -- derived from stellar kinematics (Jardel et al 2011), the mass accretion rate in Eddington units,  $(dm / dt)_{Edd} =  3 \times 10^{-5}$  -- derived from  the bolometric luminosity of the source after the integration of the SED, and assuming a 6\% mass to energy conversion efficiency (Frank et al. 2002), and the  disc orientation, set to be equal to the jet inclination angle measured at sub- parsec scales, 66  degrees  -- derived from the jet -counter jet brightness ratio and apparent speed (Yan et al. 2024). The overall  radio to X-rays  SED is fit with the emission of a power-law jet. This approach follows  the reasoning and previous works on the spectral  modelling  of sub-Eddington  BH (Falcke et al. 2004 and references there in). We use a simple parametrisation of a jet-core emission with  three power-laws which account for the jet particle acceleration and cooling, the third power law in the X-rays accounts for the   total Compton emission of the  jet  and  disc photons  (Pacholczyk 1970). A physical modelling of the jet properties in Sombrero will be reported in Duncan et al. (in prep.). 

Both components, jet and disc were fit to the Sombrero spectrum. The disc parameters derived from the fit are the effective temperature,  $T_{\rm eff}$,  the internal  and external radii of the disc,  $R_{in}$ and $R_{out}$,  and the BH spin, $a$. The formal best fit values are $T_{\rm eff}  \sim 10^4$~K, $R_{in}$ = 9.7 Rg, $a$ = 0.4. $R_{out}$ is  limited to an upper limit, $>$ 200 Rg,  this is because the disc emission decays with  decreasing frequency whereas the jet emission  dominates with decreasing frequencies (Fig. 1). A parameter study of $T_{\rm eff}$ and $R_{in}$ against the whole range of BH spin values gives  stable $T_{\rm eff}$ and $R_g$ within 10 \% -15\% of the nominal best value, regardless of BH spin.  Thus, the  BH spin is not constrained by the SED but $T_{\rm eff}$ and $R_{in}$ are tightly set by the peak of the emission bump in the optical  and the monotonic drop of the emission to the  ultraviolet, respectively. This is in line with Campitiello's et al. (2018)   parameter study of an accretion disc. 

The jet parameters derived from the fit are in agreement with those derived in the previous work prior the inclusion of JWST infrared data,  but the slope of the  power-law in the infrared - optical range, $\alpha-IRO$,  is now  steeper: $-3 \pm1$ in this work, (Fig.1), vs $ -1.7 \pm 0.01$ in Fernandez-Ontiveros et al (2023). This is due to the inclusion of the disc in the fit which reduces the jet contribution in the spectral region where the disc dominates, the near-IR - UV range, in turn the jet spectrum becomes steeper toward the infrared.

The variability of the Sombrero's core is reflected in the scatter of the data in the UV- optical range in the SED (Sect. ~\ref{characterisation}). All the data are used with equal weight in the fitting process.  Thus the variability  is effectively  the main error source in the fitting process, the average standard deviation is  in the 10\% - 50\% range (Fig. 1). 

Finally, we comment  on the expected   Compton contribution from the disc to the observed SED.  Given the disc emission peaks in the optical - IR range,  the  Compton  contribution  is expected  to emerge at energies beyond the X-ray range sampled by this SED. We next  estimate  the peak of the  Compton emission using  the jet model calculations in Fernandez-Ontiveros et al. (2023) for NGC 1052, which has a similar Eddington luminosity ratio and SED  to the  nucleus of the Sombrero galaxy. In NGC1052, the peak of the jet emission also lies  in the infrared - optical range. From the jet model in that reference and  Lorentz factors of a few hundred typical in radio-galaxies,     the  Compton emission arises from the up-scattering of  seed photons with frequencies in the infrared - optical range, the Compton peak is predicted beyond $10^{20}$ ~Hz  (Fig. 8 in Fernandez-Ontiveros et al. 2023 ).   Assuming similar jet parameters for the Sombrero's nucleus,   the disc's Compton contribution should likewise appear at comparably high energies. The decline of the Compton emission towards the lower X-ray energies in the model is moreover consistent with the slope of the power law  spectrum fitted to the Sombrero's SED in Fig. 1,  indicating   that the disc's Compton contribution in this range is minor.

\end{appendix}

\end{document}